\documentclass[10pt,a4paper]{article}

\usepackage[margin=1in]{geometry}
\usepackage{graphicx}
\usepackage{amsmath,amsthm,amsfonts,amssymb,mathrsfs}
\usepackage{bm}
\usepackage{xcolor}
\usepackage{booktabs}
\usepackage{float}
\usepackage{algpseudocode,algorithm}
\usepackage{placeins}
\usepackage{array}
\usepackage{url}
\usepackage{textcomp}
\usepackage{cite}
\usepackage{etoolbox}
\usepackage[colorlinks=true,allcolors=black]{hyperref}
\patchcmd{\abstract}{\small}{}{}{}
\newtheorem{theorem}{Theorem}[section]
\newtheorem{lemma}[theorem]{Lemma}
\newtheorem{corollary}[theorem]{Corollary}

\newtheorem{assumption}[theorem]{Assumption}
\newtheorem{remark}[theorem]{Remark}

\newcommand{\R}{\mathbb{R}}
\newcommand{\col}{\operatorname{col}}
\newcommand{\diag}{\operatorname{diag}}
\newcommand{\rank}{\operatorname{rank}}
\newcommand{\vecv}{\operatorname{vecv}}
\newcommand{\vecs}{\operatorname{vecs}}

\allowdisplaybreaks[4]
\hypersetup{pdftitle={A New Approach of State Parametrization for Data-Driven Output Feedback LQR},
  pdfauthor={Qihua Chen; Mingxiang Liu; Lili Wang; Zhiyun Lin; Minyue Fu}}

\title{A New Approach of State Parametrization for Data-Driven Output Feedback LQR%
\thanks{This work was supported by Guangdong Basic and Applied Basic Research Foundation (2024A1515010193, 2025B1515120042), National Natural Science Foundation of China (62121004, 62273100, 62550003, U23A20325), Guangdong Science and Technology Program (2024B1212010002), and Shenzhen Science and Technology Program (KQTD20221101093557010).}}
\date{November 23, 2026}
\author{%
Qihua Chen\thanks{Qihua Chen, Mingxiang Liu, Lili Wang, and Zhiyun Lin are with the Guangdong Provincial Key Laboratory of Fully Actuated System Control Theory and Technology, School of Automation and Intelligent Manufacturing, Southern University of Science and Technology, Shenzhen 518055, P. R. China (e-mails: 12631562@mail.sustech.edu.cn; liumx@ieee.org; wangll@sustech.edu.cn; linzy@sustech.edu.cn). Corresponding author: Zhiyun Lin.}
~~~~Mingxiang Liu\footnotemark[2]
~~~~Lili Wang\footnotemark[2]\\
Zhiyun Lin\footnotemark[2]
~~~~and Minyue Fu\thanks{Minyue Fu is with the School of Automation, Guangdong University of Technology, Guangzhou 510006, China (e-mail: brianfu2106@outlook.com).}}

\begin{document}

\maketitle

\begin{abstract}
This paper develops a new state parametrization approach for data-driven output feedback linear quadratic regulator (LQR) design for unknown continuous-time multi-input multi-output systems. {Unlike previous state parametrization methods based on Luenberger observers, the proposed Sylvester equation construction asymptotically represents the unavailable state using a directly generated filtered-state vector. For a $n$-dimensional system with $m$ inputs and $p$ outputs, the construction uses $m$ input-driven $n$-dimensional filters and one output-driven $n$-dimensional filter}, and its state parametrization matrix is full row rank by construction. The resulting learning equations reduce the computational burden and relax the solvability conditions of the conventional full $p$ output-driven filters based value iteration (VI) formulation, without requiring column-pivoted QR decomposition for component selection before learning. The approach applies to stabilizable and observable plants. Convergence is established for the ideal error-free parametrization through an auxiliary LQR system. The performance analysis explicitly accounts for the state parametrization transient and establishes exponential decay of the gap between the implemented cost and the optimal cost of the original LQR problem. A numerical example illustrates the state parametrization and control performance.

\end{abstract}

\section{Introduction}
\label{sec:introduction}
Linear quadratic regulator (LQR) design provides a standard framework for optimal control of linear systems. In the model-based setting, the optimal state-feedback gain is obtained from an algebraic Riccati equation (ARE), and an observer can be combined with the controller when the state is not directly measurable \cite{AndersonMoore1990}. These designs, however, rely on accurate knowledge of the plant dynamics, motivating data-driven approaches that learn control policies directly from measured data. Hybrid-driven recurrent learning has also been developed for LQR control of uncertain systems by combining nominal model information with measured state trajectories \cite{Yan2026}.

Research then progressed toward learning the LQR controller without identifying the plant. Early reinforcement learning (RL) studies developed policy-iteration methods for adaptive linear quadratic control \cite{Bradtke1994,Vrabie2009,Jiang2012} and value iteration (VI) without an initially stabilizing policy \cite{Bian2016}. Since these methods require state measurements, an off-policy output-feedback RL method using measured input--output data was formulated in \cite{Modares2016}, while a dynamic output-feedback method based on a model-free observer and filtered state parametrization was introduced in \cite{Rizvi2019}. The latter approach was extended to linear differential zero-sum games in \cite{Rizvi2020Game}, and its state parametrization conditions were analyzed in \cite{Rizvi2023}. A different line of work constructed internal states for dynamic output-feedback learning \cite{Xie2024} and introduced input-output-driven internal dynamics to compensate for observer errors \cite{Xie2025}. Related developments include data-driven optimal output regulation based on the internal model principle \cite{LinHuang2025} and output-feedback LQR based on a canonical nonminimal realization generated by adaptive filters \cite{LiEtAl2026}.

Despite these advances, existing filter-based state parametrization methods still face limitations arising from their {filtered state} construction and the associated convergence analysis. In the conventional {approach} in \cite{Rizvi2019}, {the state parametrization is constructed from the perspective of a Luenberger observer:} for a $n$-dimensional system with $m$ inputs and $p$ outputs, an $n$-dimensional filter is assigned to each input and output channel, resulting in a complete {filtered state} of dimension $d_o=n(m+p)$. A subtle issue also arises in the convergence analysis of VI. In particular, the value matrix induced in the {filtered representation} is necessarily rank deficient when $d_o>n$, so it cannot represent an arbitrary positive-definite initialization. Therefore, convergence cannot be justified solely by transferring the state-feedback VI convergence result through this representation. A more rigorous theoretical foundation was provided in \cite{Lin2025} by introducing an ancillary LQR system, establishing its correspondence with the original LQR problem, and extending the VI convergence result to arbitrary positive-semidefinite initializations under stabilizability and detectability conditions. Nevertheless, this approach retains the original $d_o$-dimensional filter structure and is not directly applicable to multi-input multi-output (MIMO) systems. More recently, the intrinsic linear dependence of the conventional {filtered representation} in MIMO systems was identified in \cite{Chen2026}, where it was established that only $d_r=n(m+1)$ independent components are available under controllability and observability assumptions. By employing column-pivoted QR (CPQR) decomposition, their method eliminates redundant components from the learning equations. However, it still requires constructing the complete $d_o$-dimensional {filtered state} and the corresponding data matrices before performing data-dependent component selection, and its theoretical development retains the controllability assumption on the plant. These limitations motivate a fundamentally different state parametrization approach that directly generates a nonredundant filtered representation for general stabilizable MIMO systems.

This paper develops a new state parametrization approach for data-driven output feedback LQR of continuous-time MIMO systems. A Sylvester-equation construction relates the unknown state to filters with user-selected parameters. Using one $n$-dimensional filter for each input and a single $n$-dimensional filter driven by the output vector, the approach directly generates a $d_r=n(m+1)$-dimensional {filtered state} whose state parametrization matrix is full row rank by construction. Consequently, the approach reduces the computational burden, relaxes the solvability conditions of the existing VI algorithm, and is directly applicable to MIMO systems. Unlike the approach in \cite{Chen2026}, the approach does not require CPQR decomposition to select linearly independent components from the complete filtered data before learning. The required rank condition can be imposed and checked directly on the regression constructed from the proposed {filtered representation}. The approach also applies to stabilizable plants, including uncontrollable ones, provided that they are observable. As in the state parametrization approaches in \cite{Rizvi2019,Lin2025,Chen2026}, our proposed state parametrization has an exponentially decaying transient error. We evaluate the implemented output feedback cost from the controller implementation time and compare it with the optimal cost of the original LQR problem initialized at the same plant state. We prove that the resulting nonnegative cost gap decays exponentially.

The remainder of this paper is organized as follows. Section~\ref{sec:problem} formulates the output feedback LQR problem. Section~\ref{sec:main-results} develops the state parametrization, establishes the correspondence between the Riccati solutions, and presents the data-based learning algorithm. Section~\ref{sec:numerical-example} provides a numerical example, and Section~\ref{sec:conclusion} concludes the paper.

\emph{Notation:} $\R^n$ denotes the $n$-dimensional real Euclidean space, $I_n$ is the $n\times n$ identity matrix, and $0$ denotes a zero matrix of compatible dimension. For a matrix $X$, $X^\top$, $\rank(X)$, and $\operatorname{vec}(X)$ denote its transpose, rank, and column-wise vectorization, respectively. $\|\cdot\|$ denotes the Euclidean norm for vectors and the induced norm for matrices, and $\|\cdot\|_F$ denotes the Frobenius norm. The spectrum of $X$ is denoted by $\sigma(X)$, and $\lambda_i(X)$ denotes its $i$th eigenvalue, counted with algebraic multiplicity. The spaces of real symmetric and positive-semidefinite matrices are denoted by $\mathbb S^n$ and $\mathbb S_+^n$, respectively; $X>0$ ($X\geq0$) means that $X$ is symmetric positive definite (semidefinite). The Kronecker product is denoted by $\otimes$, and $\col(\cdot)$ stacks its arguments into a column vector. For $x=[x_1,\ldots,x_n]^\top$, $\vecv(x)$ stacks the quadratic monomials $x_ix_j$, $1\leq i\leq j\leq n$, in lexicographic order. For $P=[p_{ij}]\in\mathbb S^n$, $\vecs(P)$ stacks the diagonal entries and twice the upper-triangular off-diagonal entries in the corresponding order, so that $x^\top Px=\vecv(x)^\top\vecs(P)$.

\section{Problem Formulation}
\label{sec:problem}
Consider a continuous-time linear system
\begin{equation}
\dot x(t)=Ax(t)+Bu(t),\qquad y(t)=Cx(t),
\label{eq:plant}
\end{equation}
where $x(t)\in\R^n$ is the plant state, $u(t)\in\R^m$ is the control input, and $y(t)\in\R^p$ is the measured output. The matrices $A\in\R^{n\times n}$, $B\in\R^{n\times m}$, and $C\in\R^{p\times n}$ are constant matrices, while the state, input, and output dimensions $n$, $m$, and $p$, respectively, are assumed known.

The following assumptions are used in the subsequent development.

\begin{assumption}
The pair $(A,B)$ is stabilizable.
\label{ass:stabilizable}
\end{assumption}

\begin{assumption}
The pair $(C,A)$ is observable.
\label{ass:observable}
\end{assumption}

Consider the infinite-horizon quadratic performance index
\begin{equation}
{J(x_0,u)=\int_{t_0}^\infty
 \left[y^\top(\tau)Q_y y(\tau)+u^\top(\tau)Ru(\tau)\right]d\tau,}
\label{eq:cost}
\end{equation}
where $x_0=x(t_0), t_0\geq0$. $Q_y=Q_y^\top>0$ and $R=R^\top>0$ are known weighting matrices. The LQR problem considered in this paper is to find a stabilizing control law that minimizes the performance index \eqref{eq:cost}. Define $Q=C^\top Q_y C$. Under Assumptions~\ref{ass:stabilizable} and~\ref{ass:observable}, the ARE
\begin{equation}
A^\top P+PA+Q-PBR^{-1}B^\top P=0
\label{eq:are}
\end{equation}
 admits a unique stabilizing solution $P^*=P^{*\top}>0$, and the optimal state-feedback law is
\begin{equation}
    u^*(t)=K^*x(t),\qquad K^*=-R^{-1}B^\top P^*.
\label{eq:optimalstatefeedback}
\end{equation}

Because $A$, $B$, and $C$ are unknown and $x$ is unavailable, neither the ARE \eqref{eq:are} nor the optimal law \eqref{eq:optimalstatefeedback} can be implemented directly. {The objective is therefore to develop a data-driven learning method that asymptotically realizes the optimal state-feedback law \eqref{eq:optimalstatefeedback} through dynamic output feedback using only measured input--output data, without identifying the plant matrices. }

\section{Main Results}
\label{sec:main-results}
This section first constructs an input--output state parametrization that directly generates the $n(m+1)$-dimensional {filtered representation} and establishes its full-row-rank property without requiring plant controllability. It then establishes the correspondence between the augmented and original Riccati solutions and derives a data-driven output feedback learning algorithm from measured data. Finally, it establishes exponential decay of the gap between the implemented cost and the original optimal cost despite the state parametrization transient.

\subsection{A New Input-Output State Parametrization}
{\sloppy
This subsection develops a filter-based state parametrization of the unavailable
state. We first establish the Sylvester-equation properties and
input-matching matrices needed for the filter design.\par}

Let $E\in\R^{n\times n}$ be a user-selected Hurwitz matrix with
$n$ distinct eigenvalues satisfying
$\sigma(E)\cap\sigma(A)=\varnothing$. For $G\in\R^{n\times p}$,
consider the Sylvester equation
\begin{equation}
    TA-ET=GC,
\label{eq:sylvester}
\end{equation}
where $T\in\R^{n\times n}$ is the unknown matrix.

\begin{lemma}
If $\sigma(E)\cap\sigma(A)=\varnothing$, Eq.~\eqref{eq:sylvester} has a unique solution $T(G)$ for every $G\in\R^{n\times p}$, and the solution mapping $G\mapsto T(G)$ is linear.
\label{lem:Tlinear}
\end{lemma}

\begin{proof}
Vectorizing both sides of \eqref{eq:sylvester} gives
\begin{equation}
\left(A^\top\otimes I_n-I_n\otimes E\right)\operatorname{vec}(T)
=\left(C^\top\otimes I_n\right)\operatorname{vec}(G).
\label{eq:vectorizedSylvester}
\end{equation}
Define
\begin{equation*}
    \mathcal S=A^\top\otimes I_n-I_n\otimes E.
\end{equation*}
Consider the complex Schur decompositions
\begin{equation*}
    A^\top=Q_AU_AQ_A^*,\qquad E=Q_EU_EQ_E^*,
\end{equation*}
where $Q_A$ and $Q_E$ are unitary, $U_A$ and $U_E$ are upper triangular, and ${}^*$ denotes the conjugate transpose. Let $\mathcal Q=Q_A\otimes Q_E$. We have
\begin{align}
\mathcal Q^*\mathcal S\mathcal Q
&=(Q_A^*A^\top Q_A)\otimes I_n
-I_n\otimes(Q_E^*EQ_E)\nonumber\\
&=U_A\otimes I_n-I_n\otimes U_E.
\label{eq:SchurS}
\end{align}
The matrix on the right-hand side is upper triangular because $U_A$ and $U_E$ are upper triangular. Its diagonal entries are
\begin{equation*}
    (U_A)_{ii}-(U_E)_{jj}
    =\lambda_i(A)-\lambda_j(E),\quad i,j=1,\ldots,n,
\end{equation*}
where $\sigma(A^\top)=\sigma(A)$ has been used. We can obtain
\begin{equation}
    \sigma(\mathcal S)
    =\left\{\lambda_i(A)-\lambda_j(E):i,j=1,\ldots,n\right\}.
\end{equation}
Thus, $0\in\sigma(\mathcal S)$ only if $A$ and $E$ share an eigenvalue. Since $\sigma(E)\cap\sigma(A)=\varnothing$, $\mathcal S$ is nonsingular. Therefore,
\begin{equation}
\operatorname{vec}(T)=\mathcal L\operatorname{vec}(G),
\qquad
\mathcal L=\mathcal S^{-1}\left(C^\top\otimes I_n\right),
\label{eq:TlinearG}
\end{equation}
which proves both uniqueness and linearity of the solution mapping $G\mapsto T(G)$.
\end{proof}

\begin{remark}
Although $A$ is unknown, the spectral separation condition need not be
verified using knowledge of $A$. 
Since the fixed matrix $A$ has only finitely many eigenvalues, the set of
choices for which an eigenvalue of $E$ coincides with an eigenvalue of $A$
has Lebesgue measure zero and hence $\sigma(E)\cap\sigma(A)=\varnothing$ holds with probability one.

\end{remark}

\begin{lemma}
If $(C,A)$ is observable and $E$ has $n$ distinct eigenvalues, there exist a $G_0\in\R^{n\times p}$ and a nonsingular matrix $T_0\in\R^{n\times n}$ satisfying
\begin{equation}
    T_0A-ET_0=G_0C.
\end{equation}
\label{lem:Texistence}
\end{lemma}

\begin{proof}
Since $(C,A)$ is observable, observer pole assignment gives an observer gain $L\in\R^{n\times p}$ such that
\begin{equation}
    \sigma(A-LC)=\sigma(E).
\end{equation}
Because these eigenvalues are distinct, there exists a real nonsingular matrix $T_0$ satisfying
\begin{equation}
    T_0(A-LC)=ET_0.
\end{equation}
Setting $G_0=T_0L$ shows that $T_0$ is a nonsingular solution of \eqref{eq:sylvester}.
\end{proof}

\begin{corollary}
Under the conditions of Lemmas~\ref{lem:Tlinear} and~\ref{lem:Texistence}, $\det T(G)$ is a nonzero polynomial in the entries of $G$. Consequently, $T(G)$ is nonsingular with probability one whenever $G$ is drawn from an absolutely continuous distribution.
\label{cor:Tgeneric}
\end{corollary}

\begin{proof}
Equation~\eqref{eq:TlinearG} implies that every entry of $T(G)$ is a linear function of the entries of $G$. Hence,
\begin{equation}
    q(G)=\det T(G)
\end{equation}
is a polynomial in the entries of $G$. Since $q(G_0)\neq0$, this polynomial is not identically zero. Its zero set
\begin{equation}
    \mathcal Z_G=\left\{G\in\R^{n\times p}:q(G)=0\right\}
\end{equation}
has Lebesgue measure zero. Thus, for any probability distribution absolutely continuous with respect to Lebesgue measure,
\begin{equation}
    \mathbb P\{\det T(G)=0\}=0,
\end{equation}
which proves the almost-sure nonsingularity claim.
\end{proof}

\begin{lemma}
Suppose that $(E,b)$ is controllable and partition $B=[B_1~B_2~\cdots~B_m]$, where $B_i\in\R^n$. Then, for every $i\in\{1,\ldots,m\}$, there exists a polynomial matrix
\begin{equation}
    M_i=\theta_{i,0}I+\theta_{i,1}E+\cdots+\theta_{i,n-1}E^{n-1}
\label{eq:Mi}
\end{equation}
that satisfies
\begin{equation}
    M_i b=TB_i,\qquad M_iE=EM_i.
\label{eq:Mib}
\end{equation}
\label{lem:Mi}
\end{lemma}

\begin{proof}
Since $(E,b)$ is controllable, its controllability matrix
$\mathcal C_E=\begin{bmatrix}b&Eb&\cdots&E^{n-1}b\end{bmatrix}$ is
invertible. Hence, for each $B_i$, define the coefficient vector
\begin{equation}
    \theta_i=
    \begin{bmatrix}
        \theta_{i,0}&\theta_{i,1}&\cdots&\theta_{i,n-1}
    \end{bmatrix}^{\top}
    =\mathcal C_E^{-1}TB_i.
\label{eq:thetaMi}
\end{equation}
With $M_i$ defined by \eqref{eq:Mi}, one obtains
\begin{equation}
M_i b=\sum_{k=0}^{n-1}\theta_{i,k}E^kb=\mathcal C_E\theta_i
=\mathcal C_E\mathcal C_E^{-1}TB_i=TB_i.
\end{equation}
Since $M_i$ is a polynomial in $E$, we also have
\begin{equation}
    M_iE=EM_i.
\end{equation}
\end{proof}

Choose $b\in\R^n$ such that $(E,b)$ is controllable and fix a
matrix $G$ for which \eqref{eq:sylvester} has a nonsingular solution
$T$, as guaranteed by Corollary~\ref{cor:Tgeneric}.
Construct the input and output filters
\begin{subequations}
\label{eq:newfilters}
\begin{align}
    \dot\zeta_{u_i}(t)&=E\zeta_{u_i}(t)+b u_i(t),
    \quad i=1,\ldots,m,
    \label{eq:inputfilter}\\
    \dot\zeta_y(t)&=E\zeta_y(t)+Gy(t).
    \label{eq:outputfilter}
\end{align}
\end{subequations}
and stack their states into
\begin{equation}
    z(t)=\col\big(\zeta_{u_1}(t),\ldots,\zeta_{u_m}(t),
    \zeta_y(t)\big)\in\R^{d_r},
\label{eq:znew}
\end{equation}
where $d_r=n(m+1)$. The following theorem establishes the
resulting state parametrization.

\begin{theorem}
\label{thm:parametrization}
Suppose that the conditions of Lemmas~\ref{lem:Tlinear}--\ref{lem:Mi}
hold and $E$ is Hurwitz.
Construct the filters \eqref{eq:newfilters} and define $z$ by
\eqref{eq:znew}. Then the state $x(t)$ can be parametrized as
\begin{equation}
    x(t)=\mathcal Mz(t)+\varepsilon(t),
\label{eq:stateparam}
\end{equation}
where
\begin{equation}
    \mathcal M=T^{-1}
    \begin{bmatrix}M_1&M_2&\cdots&M_m&I_n\end{bmatrix},
\label{eq:Mcal}
\end{equation}
and $M_i$ are the input-matching matrices from Lemma~\ref{lem:Mi}.
Furthermore, $\varepsilon(t)$ converges exponentially to zero.
\end{theorem}

\begin{proof}
By Lemma~\ref{lem:Mi}, the matrices $M_i$ satisfy
$M_ib=TB_i$ and $M_iE=EM_i$.
Define
\begin{equation}
    w(t)=\zeta_y(t)+\sum_{i=1}^m M_i\zeta_{u_i}(t).
\label{eq:w}
\end{equation}
Using the filter dynamics in \eqref{eq:newfilters} and equations \eqref{eq:Mib}, one obtains
\begin{align*}
\dot w
&=E\zeta_y+GCx+\sum_{i=1}^m M_i(E\zeta_{u_i}+bu_i)\\
&=Ew+GCx+TBu.
\end{align*}
Substituting $GC=TA-ET$ from \eqref{eq:sylvester} and using $\dot x=Ax+Bu$ yields
\begin{equation}
\dot w-Ew=(TA-ET)x+TBu=T\dot x-ETx.
\label{eq:wdyn}
\end{equation}
Define the state parametrization error
\begin{equation*}
    \eta(t)=Tx(t)-w(t).
\end{equation*}
It follows from \eqref{eq:wdyn} that
\begin{equation}
    \dot\eta=T\dot x-\dot w=E(Tx-w)=E\eta.
\label{eq:etadynamics}
\end{equation}
Therefore,
\begin{equation}
    \eta(t)=e^{Et}\eta(0),
\label{eq:etasolution}
\end{equation}
where
\begin{equation*}
    \eta(0)=Tx(0)-\zeta_y(0)-\sum_{i=1}^m M_i\zeta_{u_i}(0).
\end{equation*}
On the other hand, the definitions of $w$ and $z$ imply
\begin{equation}
    w(t)=\begin{bmatrix}M_1&M_2&\cdots&M_m&I_n\end{bmatrix}z(t).
\label{eq:wMz}
\end{equation}
Since $Tx=w+\eta$ and $T$ is nonsingular,
\begin{equation}
x(t)=T^{-1}\begin{bmatrix}M_1&\cdots&M_m&I_n\end{bmatrix}z(t)+T^{-1}e^{Et}\eta(0).
\label{eq:xexpanded}
\end{equation}
Using \eqref{eq:Mcal} and defining
\begin{equation}
    \varepsilon(t)=T^{-1}e^{Et}\eta(0)
\label{eq:epsilonexplicit}
\end{equation}
yields $x(t)=\mathcal Mz(t)+\varepsilon(t)$. Since $E$ is Hurwitz, $e^{Et}$ converges to zero exponentially, and hence so does $\varepsilon(t)$. This proves \eqref{eq:stateparam}.
Finally, the block $T^{-1}$ in \eqref{eq:Mcal} is nonsingular,
so $\rank(\mathcal M)=n$.
\end{proof}

\begin{remark}
The matrices $T$, $M_i$, and $\mathcal M$ are introduced only for analysis and are not required to run the filters. The filters in \eqref{eq:newfilters} require only the measured signals $u$ and $y$ and the user-selected matrices $E$, $b$, and $G$.
\end{remark}

\begin{remark}
The full-row-rank condition is a central distinction from conventional state parametrization methods. The conventional state parametrization in \cite{Rizvi2020Game} requires its unknown state parametrization matrix to be full row rank. It was subsequently shown in \cite{Lin2025} that controllability of the plant pair $(A,B)$ is sufficient to guarantee full row rank of that state parametrization matrix. In contrast, it follows immediately from \eqref{eq:Mcal} that $\mathcal M$ is full row rank. The construction uses observability of $(C,A)$ to obtain $T$ and controllability only of the user-selected filter pair $(E,b)$ to construct $M_i$. The plant pair $(A,B)$ need only be stabilizable for the LQR and learning results; it need not be controllable.
\end{remark}

\begin{remark}
The conventional state parametrization{, constructed from the perspective of a Luenberger observer,} assigns an $n$-dimensional filter to each of the $m$ inputs and each of the $p$ outputs, giving $d_o=n(m+p)$.
The proposed construction replaces the $p$ scalar-output filters by the single vector-output filter \eqref{eq:outputfilter}, thereby reducing the dimension by $d_o-d_r=n(p-1)$.
The two constructions have the same dimension when $p=1$, whereas the reduction is strict for every multi-output system with $p>1$.
\end{remark}

\subsection{{ARE Equivalence Between the Auxiliary and Original Systems}}
\label{sec:riccati-equivalence}

This subsection shows that the stabilizing ARE solution of the augmented system represents the original LQR solution.

Define
\begin{equation}
\begin{aligned}
    z_u&=\col(\zeta_{u_1},\ldots,\zeta_{u_m}),\qquad F=I_m\otimes E,\\
    H&=I_m\otimes b,\qquad U=\begin{bmatrix}M_1&\cdots&M_m\end{bmatrix}.
\end{aligned}
\label{eq:augmentedFilterBlocks}
\end{equation}
The construction in Theorem~\ref{thm:parametrization} gives
$UF=EU$, $UH=TB$, and $\mathcal M=T^{-1}[U~I_n]$.
Using $x=\mathcal Mz+\varepsilon$ in the filter equations yields
\begin{equation}
    \dot z=\mathcal A z+\mathcal B u+\mathcal D\varepsilon,
\label{eq:augmentedFilterSystem}
\end{equation}
where
\begin{equation}
\begin{aligned}
    \mathcal A&=
    \begin{bmatrix}
        F&0\\
        GCT^{-1}U&E+GCT^{-1}
    \end{bmatrix},\\
    \mathcal B&=\begin{bmatrix}H\\0\end{bmatrix},
    \qquad
    \mathcal D=\begin{bmatrix}0\\GC\end{bmatrix}.
\end{aligned}
\label{eq:augmentedFilterMatrices}
\end{equation}

By Theorem~\ref{thm:parametrization}, the residual $\varepsilon(t)$
converges exponentially to zero. The subsequent Riccati and learning
analyses first consider the ideal state parametrization $\varepsilon\equiv0$;
the gap between the implemented cost and the original optimal cost
and its exponential decay are addressed in
Section~\ref{sec:performance-discrepancy}. Under the ideal state parametrization,
the filtered system becomes
\begin{equation}
    \dot z=\mathcal A z+\mathcal B u,\qquad y=C\mathcal Mz.
\label{eq:idealAugmentedFilterSystem}
\end{equation}

\begin{lemma}
\label{lem:augmented-stabilizability-detectability}
Let Assumptions~\ref{ass:stabilizable} and~\ref{ass:observable} hold,
and choose the filters as in Theorem~\ref{thm:parametrization} with
nonsingular $T$. Then $(\mathcal A,\mathcal B)$ is stabilizable
and $(Q_y^{1/2}C\mathcal M,\mathcal A)$ is detectable,
where $\mathcal A$ and $\mathcal B$ are defined in
\eqref{eq:augmentedFilterMatrices}.
\end{lemma}

\begin{proof}
Consider the coordinate transformation
\begin{equation}
    \xi=Sz=\col(\mathcal Mz,z_u),\qquad
    S=\begin{bmatrix}
        T^{-1}U&T^{-1}\\
        I_{nm}&0
    \end{bmatrix}.
\label{eq:augmentedCoordinateChange}
\end{equation}
It is invertible: if $\xi=\col(x_r,z_u)$, then
$\zeta_y=Tx_r-Uz_u$. The identities $UF=EU$, $UH=TB$,
and $TA-ET=GC$ give
\begin{equation}
\begin{aligned}
    \widehat A&=S\mathcal A S^{-1}
             =\begin{bmatrix}A&0\\0&F\end{bmatrix},\\
    \widehat B&=S\mathcal B=\begin{bmatrix}B\\H\end{bmatrix},\\
    \widehat Q&=S^{-\top}\mathcal M^\top Q\mathcal M S^{-1}
             =\begin{bmatrix}Q&0\\0&0\end{bmatrix}.
\end{aligned}
\label{eq:transformedAugmentedSystem}
\end{equation}

By Assumption~\ref{ass:stabilizable}, there exists a gain $K_s$
such that $A+BK_s$ is Hurwitz. With $\widehat K_s=[K_s~0]$,
\begin{equation*}
    \widehat A+\widehat B\widehat K_s
    =\begin{bmatrix}A+BK_s&0\\HK_s&F\end{bmatrix}.
\end{equation*}
Since $F=I_m\otimes E$ is Hurwitz, this block lower-triangular
matrix is Hurwitz. The gain $\bar K_s=\widehat K_s S$ therefore gives
\begin{equation*}
    \mathcal A+\mathcal B\bar K_s
    =S^{-1}(\widehat A+\widehat B\widehat K_s)S,
\end{equation*}
which is Hurwitz. Hence $(\mathcal A,\mathcal B)$ is stabilizable.

For detectability, observability of $(C,A)$ guarantees the
existence of a matrix $L$ such that $A-LC$ is Hurwitz. Set
\begin{equation*}
    \widehat L=\begin{bmatrix}LQ_y^{-1/2}\\0\end{bmatrix},
    \qquad \bar L=S^{-1}\widehat L.
\end{equation*}
Then
\begin{equation*}
    \widehat A-\widehat L[Q_y^{1/2}C~0]
    =\begin{bmatrix}A-LC&0\\0&F\end{bmatrix}
\end{equation*}
is Hurwitz. Since $\mathcal M S^{-1}=[I_n~0]$,
\begin{equation*}
    \mathcal A-\bar LQ_y^{1/2}C\mathcal M
    =S^{-1}\big(\widehat A-\widehat L[Q_y^{1/2}C~0]\big)S
\end{equation*}
is also Hurwitz. Hence $(Q_y^{1/2}C\mathcal M,\mathcal A)$
is detectable.
\end{proof}

{For system \eqref{eq:idealAugmentedFilterSystem}, define the following
infinite-horizon quadratic performance index:}
\begin{equation}
{\bar J(z_0,u)=\int_{t'_0}^\infty
       \left(z^\top\mathcal M^\top Q\mathcal M z+u^\top Ru\right)d\tau,}
\label{eq:augmentedCost}
\end{equation}
{where $z_0=z(t'_0), t'_0\ge0$.}
{The ARE associated with this LQR problem is}
\begin{equation}
{\mathcal A^\top\bar P+\bar P\mathcal A+\mathcal M^\top Q\mathcal M
-\bar P\mathcal B R^{-1}\mathcal B^\top\bar P=0.}
\label{eq:augmentedARE}
\end{equation}

{The following theorem relates the augmented ARE
\eqref{eq:augmentedARE} to the original ARE \eqref{eq:are}.}

\begin{theorem}
\label{thm:riccati-equivalence}
Let Assumptions~\ref{ass:stabilizable} and~\ref{ass:observable} hold,
and choose the filters as in Theorem~\ref{thm:parametrization}. Then \eqref{eq:augmentedARE} has the unique
positive-semidefinite stabilizing solution and associated gain
\begin{equation}
    \bar P^*=\mathcal M^\top P^*\mathcal M,\qquad
    \bar K^*=K^*\mathcal M,
\label{eq:augmentedOptimalSolution}
\end{equation}
where $P^*$ solves the original ARE~\eqref{eq:are} and $K^*=-R^{-1}B^\top P^*$ .

\end{theorem}

\begin{proof}
By Lemma~\ref{lem:augmented-stabilizability-detectability}
and standard LQR theory \cite{AndersonMoore1990},
the augmented ARE \eqref{eq:augmentedARE} admits a unique
positive-semidefinite solution $\bar P^*$, which is stabilizing.
Under Assumptions~\ref{ass:stabilizable} and~\ref{ass:observable},
the original ARE \eqref{eq:are} admits the unique
positive-definite stabilizing solution $P^*$.

We now verify that $\mathcal M^\top P^*\mathcal M$ solves
\eqref{eq:augmentedARE}. The identities $UF=EU$, $UH=TB$,
and $TA-ET=GC$ imply
\begin{equation}
\begin{aligned}
    \mathcal M\mathcal A&=T^{-1}(E+GCT^{-1})[U~I_n]=A\mathcal M,\\
    \mathcal M\mathcal B&=T^{-1}UH=B.
\end{aligned}
\label{eq:augmentedIntertwining}
\end{equation}
Combining these identities with \eqref{eq:are} yields
\begin{equation*}
\begin{aligned}
    &\mathcal A^\top(\mathcal M^\top P^*\mathcal M)
      +(\mathcal M^\top P^*\mathcal M)\mathcal A+\mathcal M^\top Q\mathcal M\\
    &\quad-(\mathcal M^\top P^*\mathcal M)\mathcal B R^{-1}
       \mathcal B^\top(\mathcal M^\top P^*\mathcal M)\\
    &=\mathcal M^\top\big(A^\top P^*+P^*A+Q
       -P^*BR^{-1}B^\top P^*\big)\mathcal M=0.
\end{aligned}
\end{equation*}
Since $\mathcal M^\top P^*\mathcal M\geq0$, uniqueness gives
$\bar P^*=\mathcal M^\top P^*\mathcal M$.
Moreover, \eqref{eq:augmentedIntertwining} gives
\begin{equation*}
    \bar K^*=-R^{-1}\mathcal B^\top\bar P^*
            =-R^{-1}B^\top P^*\mathcal M
            =K^*\mathcal M.
\end{equation*}
\end{proof}

{Since $\mathcal Mz$ converges to $x$ exponentially, the controller $u=\bar K^* z$} exponentially converges to the optimal controller $u=K^*x$.

\subsection{Data-Driven Output Feedback Learning}
\label{sec:model-free-learning}

Theorem~\ref{thm:riccati-equivalence} identifies $\bar P^*$ and
$\bar K^*$ as the quantities to be learned. To compute them, we adopt
the VI method in \cite{Bian2016}, which does not
require an initially stabilizing control policy. We first describe
its model-based form for \eqref{eq:augmentedARE}, and then derive
an implementation using only the measured input $u$, output $y$,
and {filtered representation} $z$.

For a current estimate $\bar P_k=\bar P_k^\top$, the model-based
VI method forms the candidate
\begin{equation}
\begin{aligned}
    \widetilde{\bar P}_{k+1}
       ={}&\bar P_k+\alpha_k\big(
          \mathcal A^\top\bar P_k+\bar P_k\mathcal A\\
       &+\mathcal M^\top Q\mathcal M
          -\bar P_k\mathcal B R^{-1}\mathcal B^\top\bar P_k
          \big).
\end{aligned}
\label{eq:exactVIrecursion}
\end{equation}
The step-size sequence is chosen to satisfy
\begin{equation}
    \alpha_k>0,\qquad
    \sum_{k=0}^{\infty}\alpha_k=\infty,\qquad
    \sum_{k=0}^{\infty}\alpha_k^2<\infty.
\label{eq:stepsize}
\end{equation}
For the reset rule, choose an increasing sequence of radii
$r_q\to\infty$ with $r_0>\|\bar P_0\|_F$, and set
\begin{equation*}
    \bar{\mathfrak B}_q
      =\{P\in\mathbb S_+^{d_r}:\|P\|_F<r_q\},
      \qquad q\geq0.
\end{equation*}
These bounded sets are nested and exhaust $\mathbb S_+^{d_r}$.
At each iteration, the candidate is accepted if
$\widetilde{\bar P}_{k+1}\in\bar{\mathfrak B}_q$; otherwise,
the iterate is reset to $\bar P_0$ and $q$ is increased by one.

The update \eqref{eq:exactVIrecursion} involves the unknown matrices
$\mathcal A$, $\mathcal B$, and $\mathcal M^\top Q\mathcal M$.
To obtain a data-based implementation, define
\begin{subequations}
\label{eq:augmentedVIquantities}
\begin{align}
    \bar H_k&=\mathcal A^\top\bar P_k+\bar P_k\mathcal A+\mathcal M^\top Q\mathcal M,
    \label{eq:augmentedVIH}\\
    \bar K_k&=-R^{-1}\mathcal B^\top\bar P_k.
    \label{eq:augmentedVIK}
\end{align}
\end{subequations}
Then \eqref{eq:exactVIrecursion} can be written as
\begin{equation}
    \widetilde{\bar P}_{k+1}
       =\bar P_k+\alpha_k
         \big(\bar H_k-\bar K_k^\top R\bar K_k\big).
\label{eq:modelVI}
\end{equation}
It therefore suffices to determine $\bar H_k$ and $\bar K_k$
from the available signals at each iteration.
For each fixed symmetric $\bar P_k$, differentiation along
\eqref{eq:idealAugmentedFilterSystem} gives
\begin{equation}
\frac{d}{dt}\big(z^\top\bar P_kz\big)+y^\top Q_yy
=z^\top\bar H_kz-2u^\top R\bar K_kz.
\label{eq:reducedBellmanDifferential}
\end{equation}
Integrating
\eqref{eq:reducedBellmanDifferential} over $[t_j,t_j+\Delta t]$ gives the exact identity
\begin{equation}
\begin{aligned}
&\big[z^\top\bar P_kz\big]_{t_j}^{t_j+\Delta t}
 +\int_{t_j}^{t_j+\Delta t}y^\top Q_yy\,d\tau\\
&\quad=\int_{t_j}^{t_j+\Delta t}
 \big(z^\top\bar H_kz-2u^\top R\bar K_kz\big)\,d\tau.
\end{aligned}
\label{eq:reducedBellmanIntegral}
\end{equation}
Eq.~\eqref{eq:reducedBellmanIntegral} is the key data-driven output feedback learning equation. It involves only the measurable input $u$, the measurable output $y$, and the directly generated {filtered representation} $z$; neither the state $x$ nor the plant matrices $A$, $B$, and $C$ are required.

{After an initial transient interval $[0,T_{\mathrm w}]$, collect
$N$ data windows within $[T_{\mathrm w},T_{\mathrm d}]$, so that
$[t_j,t_j+\Delta t]\subseteq[T_{\mathrm w},T_{\mathrm d}]$ for every $j$.}
Let $t_j^+=t_j+\Delta t$, and define
\begin{equation}
\begin{aligned}
\Delta_z^{(j)}&=\left[\vecv\!\left(z(t_j^+)\right)-\vecv\!\left(z(t_j)\right)\right]^\top,\\
\mathcal I_{zz}^{(j)}&=\int_{t_j}^{t_j+\Delta t}\vecv(z)^\top d\tau,\\
\mathcal I_{yy}^{(j)}&=\int_{t_j}^{t_j+\Delta t}\vecv(y)^\top d\tau,\\
\mathcal I_{zu}^{(j)}&=\int_{t_j}^{t_j+\Delta t}(z\otimes u)^\top d\tau.
\end{aligned}
\label{eq:datamatrices}
\end{equation}
Let $\Delta_z$, $\mathcal I_{zz}$, $\mathcal I_{yy}$, and $\mathcal I_{zu}$ denote the matrices obtained by stacking the corresponding rows for $j=1,\ldots,N$. Then \eqref{eq:reducedBellmanIntegral} becomes
\begin{equation}
\begin{aligned}
\begin{bmatrix}
    \mathcal I_{zz}&-2\mathcal I_{zu}
\end{bmatrix}
\begin{bmatrix}
    \vecs(\bar H_k)\\[1mm]
    \operatorname{vec}(R\bar K_k)
\end{bmatrix}
={}&\Delta_z\vecs(\bar P_k)\\
&+\mathcal I_{yy}\vecs(Q_y).
\end{aligned}
\label{eq:VIregression}
\end{equation}
Under the ideal state parametrization, both $\bar H_k$ and $\bar K_k$ are obtained directly from the collected input--output data. All data matrices in \eqref{eq:VIregression} are constructed from $u$, $y$, and $z$, and the same collected data are reused at every learning iteration.

\begin{remark}
During data collection, sufficiently rich exploration signals should be injected into the applied input to provide persistent excitation. {Choose the data-collection end time $T_{\mathrm d}$ so that the data collected over $[T_{\mathrm w},T_{\mathrm d}]$ satisfy}
\begin{equation}
    \rank\begin{bmatrix}\mathcal I_{zz}&\mathcal I_{zu}\end{bmatrix}
    =\frac{d_r(d_r+1)}{2}+md_r.
\label{eq:rankVI}
\end{equation}
This condition ensures that the regression matrix in \eqref{eq:VIregression} has full column rank. In practice, exploration signals may be constructed as a sum of sinusoids with distinct frequencies, and data collection continues until \eqref{eq:rankVI} is satisfied \cite{Jiang2012}.
\label{rem:data}
\end{remark}

Under \eqref{eq:rankVI}, solving \eqref{eq:VIregression}
uniquely determines $\bar H_k$ and $\bar K_k$ for the prescribed
$\bar P_k$. Substituting these coefficients into \eqref{eq:modelVI}
implements the VI update using input--output data.
The complete procedure is given in Algorithm~\ref{alg:VI}.

\begin{algorithm}[H]
\caption{Data-Driven Output Feedback VI}
\label{alg:VI}
\begin{algorithmic}[1]
\State \textbf{Initialization.} Choose the matrices $E$, $b$, and $G$ for the filters \eqref{eq:newfilters} and set the initial state $z(0)$ to zero. Set $\bar P_0=\bar P_0^\top\ge0$ arbitrarily, $k=0$, and $q=0$.
\State {\textbf{Data collection.} Apply $u=\bar K_0z+\nu$ with an arbitrary gain $\bar K_0$ and exploration signal $\nu$. Run the filters over $[0,T_{\mathrm w}]$ to allow the state parametrization error to decay. Collect $u$, $y$, and $z$ over $[T_{\mathrm w},T_{\mathrm d}]$, choosing $T_{\mathrm d}$ so that the data matrices in \eqref{eq:datamatrices} satisfy \eqref{eq:rankVI}.}
\State {\textbf{Offline learning.} Reuse these fixed data in the following VI loop.}

\Loop
    \State Solve \eqref{eq:VIregression} for $\bar H_k$ and $\bar K_k$ using the collected data.
    \State $\widetilde{\bar P}_{k+1}\gets\bar P_k+\alpha_k
    (\bar H_k-\bar K_k^\top R\bar K_k)$.
    \If{$\widetilde{\bar P}_{k+1}\notin\bar{\mathfrak B}_q$}
        \State $\bar P_{k+1}\gets\bar P_0$ and $q\gets q+1$.
    \Else
        \State $\bar P_{k+1}\gets\widetilde{\bar P}_{k+1}$.
        \If{$\|\bar P_{k+1}-\bar P_k\|_F/\alpha_k\leq\epsilon$}
            \State Set $\bar K^*\gets\bar K_k$ and exit the loop.
        \EndIf
    \EndIf
    \State $k\gets k+1$.
\EndLoop
\State {\textbf{Control implementation.} After learning, choose $t_0\geq T_{\mathrm d}$ and apply $u(t)=\bar K^*z(t)$ for all $t\geq t_0$.}
\end{algorithmic}
\end{algorithm}

\begin{theorem}
\label{thm:VI-convergence}
Let Assumptions~\ref{ass:stabilizable} and~\ref{ass:observable} hold,
and construct the filters as in Theorem~\ref{thm:parametrization}.
Then, for any $\bar P_0=\bar P_0^\top\ge0$, the estimates
$\bar P_k$ and $\bar K_k$ generated by Algorithm~\ref{alg:VI} converge to the optimal solution
$\bar P^*$ and the optimal gain $\bar K^*$, respectively, i.e.,
\begin{equation}
\lim_{k\to\infty}\bar P_k=\bar P^*,\qquad
\lim_{k\to\infty}\bar K_k=\bar K^*.
\label{eq:VI-convergence}
\end{equation}
\end{theorem}

\begin{proof}
Under the rank condition \eqref{eq:rankVI}, the regression \eqref{eq:VIregression}
uniquely determines the coefficients $\bar H_k$ and $\bar K_k$
in \eqref{eq:augmentedVIquantities} for each prescribed $\bar P_k$.
Substituting these coefficients into \eqref{eq:modelVI} yields
exactly the model-based VI update \eqref{eq:exactVIrecursion}
for \eqref{eq:augmentedARE}.

By Lemma~\ref{lem:augmented-stabilizability-detectability},
$(\mathcal A,\mathcal B)$ is stabilizable and
$(Q_y^{1/2}C\mathcal M,\mathcal A)$ is detectable.
Hence Theorem~7 of \cite{Lin2025}, which extends
Theorem~3.3 of \cite{Bian2016} to the positive semidefinite
case, gives $\bar P_k\to\bar P^*$.
Since $\bar K_k=-R^{-1}\mathcal B^\top\bar P_k$,
it follows that $\bar K_k\to-R^{-1}\mathcal B^\top\bar P^*
=\bar K^*$.
Theorem~\ref{thm:riccati-equivalence} identifies these limits as
$\mathcal M^\top P^*\mathcal M$ and $K^*\mathcal M$,
respectively.
\end{proof}

\begin{remark}
Since $d_r>n$ and $\mathcal M$ has full row rank, $\bar P^*=\mathcal M^\top P^*\mathcal M$ is singular, with $\operatorname{rank}(\bar P^*)=n$. Consequently, an arbitrary positive-definite initialization $\bar P_0$ cannot be represented as $\mathcal M^\top P_0\mathcal M$. This observation reveals a subtle gap in the convergence justification of conventional output-feedback VI methods \cite{Rizvi2019,Xie2024}, where the learning matrices are related to the original state-feedback iterates through $\bar P_k=\mathcal M^\top P_k\mathcal M$, while arbitrary positive-definite initializations are allowed. Such a structural relation cannot hold in general, and therefore the convergence of the output-feedback VI algorithm cannot be established merely by invoking the convergence of the original state-feedback VI algorithm through this relation. Inspired by the ancillary-system construction in \cite{Lin2025}, the present analysis treats the {system in the filtered representation} as an auxiliary LQR system and establishes the convergence of its VI algorithm directly under stabilizability and detectability conditions, without imposing any structural restriction on the initial or intermediate iterates. Thus, $\bar P^*=\mathcal M^\top P^*\mathcal M$ characterizes the optimal solution rather than the entire iteration sequence.
\end{remark}

\subsection{Exponential Convergence to Optimal Performance}
\label{sec:performance-discrepancy}

\begingroup

In this subsection, consider the gain
$\bar K^*$ in Theorem~\ref{thm:VI-convergence}, and let
$t_0\geq T_{\mathrm d}$ be the time at which $u=\bar K^*z$ is first
applied. This law minimizes the performance index $\bar J$ for the ideal
system \eqref{eq:idealAugmentedFilterSystem}. However, its implementation
through the actual filters \eqref{eq:augmentedFilterSystem} is affected
by the transient state parametrization error $\varepsilon$ and does not
generally attain the minimum of the original performance index
\eqref{eq:cost}. We compare the cost of the implemented controller
from $t_0$ onward with the optimal cost of the original LQR problem
initialized at the same plant state, and show that their difference
decays exponentially as $t_0$ increases.

\begin{theorem}
\label{prop:performance-discrepancy}
Let the assumptions of Theorem~\ref{thm:riccati-equivalence} hold,
and apply the control law $u=\bar K^*z$ for
$t\geq t_0\geq T_{\mathrm d}$. Let $\hat J(t_0)$ denote the cost
\eqref{eq:cost} under this law, and let $J^*(t_0)$ denote the optimal
cost of the original LQR problem initialized at $x(t_0)$.
Then $\hat J(t_0)$ is finite, and the nonnegative cost gap
$\hat J(t_0)-J^*(t_0)$ converges to zero exponentially as $t_0\to\infty$.
\end{theorem}

\begin{proof}
For the original LQR problem initialized at $x(t_0)$, the optimal
cost is
\begin{equation*}
    J^*(t_0)=x(t_0)^\top P^*x(t_0).
\end{equation*}
Set $A_\varepsilon=T^{-1}ET$. By \eqref{eq:epsilonexplicit},
$\dot\varepsilon=A_\varepsilon\varepsilon$ and
$\varepsilon(t_0)=x(t_0)-\mathcal Mz(t_0)$.
Since $\bar K^*=K^*\mathcal M$, the implemented law is
$u=K^*(x-\varepsilon)$, and hence
\begin{equation*}
    \dot x=(A+BK^*)x-BK^*\varepsilon.
\end{equation*}
Both $A+BK^*$ and $A_\varepsilon$ are Hurwitz, so this cascade
is exponentially stable on $[t_0,\infty)$. Thus $x$, $y$, and $u$
decay exponentially, and $\hat J(t_0)$ is finite.

Since $A_\varepsilon$ is Hurwitz, the Lyapunov equation
\begin{equation}
    A_\varepsilon^\top W+WA_\varepsilon
       =-K^{*\top}RK^*
\label{eq:costDiscrepancyLyapunov}
\end{equation}
admits the unique positive-semidefinite solution
\begin{equation*}
    W=\int_0^\infty e^{A_\varepsilon^\top s}
            K^{*\top}RK^*e^{A_\varepsilon s}\,ds.
\end{equation*}
Using the original ARE \eqref{eq:are} gives
\begin{equation*}
\begin{aligned}
    \frac{d}{d\tau}(x^\top P^*x)
    ={}&-x^\top Qx-u^\top Ru\\
       &+(u-K^*x)^\top R(u-K^*x).
\end{aligned}
\end{equation*}
Integrating over $[t_0,\infty)$, using 
$u-K^*x=-K^*\varepsilon$, yields
\begin{equation}
\begin{aligned}
    \hat J(t_0)-J^*(t_0)
       &=\int_{t_0}^\infty
          \varepsilon^\top K^{*\top}RK^*\varepsilon\,d\tau\\
       &=\varepsilon(t_0)^\top W\varepsilon(t_0)\geq0.
\end{aligned}
\label{eq:costDiscrepancyIdentity}
\end{equation}
Consequently,
\begin{equation}
    0\leq \hat J(t_0)-J^*(t_0)
       \leq\|W\|\|\varepsilon(t_0)\|^2.
\label{eq:costDiscrepancyBound}
\end{equation}
By \eqref{eq:epsilonexplicit}, there exist constants
$c_\varepsilon,\alpha>0$, independent of $t_0$, such that
$\|\varepsilon(t_0)\|\leq c_\varepsilon e^{-\alpha t_0}$.
Therefore,
\begin{equation}
    0\leq \hat J(t_0)-J^*(t_0)
       \leq C e^{-2\alpha t_0}\longrightarrow0,
\label{eq:asymptoticOptimality}
\end{equation}
where $C=\|W\|c_\varepsilon^2\geq0$.
This proves the claimed exponential convergence to the original
optimal cost.
\end{proof}
\endgroup

\FloatBarrier
\section{Numerical Example}
\label{sec:numerical-example}
Consider the continuous-time MIMO system in the form of \eqref{eq:plant} with
\begin{equation*}
A=\begin{bmatrix}
0&1&0\\
-2&1&0\\
0&0&-1
\end{bmatrix},\quad
B=\begin{bmatrix}
1&0\\
0&1\\
0&0
\end{bmatrix},\quad
C=\begin{bmatrix}
1&0&-2\\
-1&1&0
\end{bmatrix}.
\end{equation*}
It can be verified that Assumptions~\ref{ass:stabilizable} and~\ref{ass:observable} are both satisfied for this system. The eigenvalues of $A$ are $0.5\pm1.3229\mathrm{i}$ and $-1$. The unstable complex-conjugate modes are controllable, whereas the eigenvalue $-1$ is uncontrollable and strictly stable. Therefore, the controllability assumption in \cite{Chen2026} is not satisfied, and the CPQR-based reduction method in that work does not apply to this example. Nevertheless, the proposed method remains applicable.

The weight matrices are $Q_y=I_2$ and $R=I_2$. Design the parameters of our filters \eqref{eq:newfilters} as
\begin{equation*}
E=\diag(-5,-6,-7),\quad b=\bm 1_3,\quad
G=\begin{bmatrix}
1&-1\\
1&-2\\
2&1
\end{bmatrix}.
\end{equation*}
The corresponding Sylvester-equation solution is
\begin{equation*}
T=\begin{bmatrix}
0.3125&-0.2188&-0.5000\\
0.3864&-0.3409&-0.4000\\
0.1724&0.1034&-0.6667
\end{bmatrix},
\end{equation*}
which is nonsingular. The state parametrization matrix in \eqref{eq:Mcal} is
\begin{equation*}
\mathcal M=\begin{bmatrix} M_1& M_2&T^{-1}\end{bmatrix},
\end{equation*}
where
\begingroup
\setlength{\arraycolsep}{4pt}
\begin{equation*}
M_1=
\begin{bmatrix}
-12.5721&11.4303&2.1418\\
-8.8264&7.0660&1.7604\\
-4.6210&4.0526&0.5685
\end{bmatrix},
\quad
M_2=
\begin{bmatrix}
8.8005&-10.0856&1.2851\\
6.1785&-6.2347&1.0562\\
3.2347&-3.5758&0.3411
\end{bmatrix}.
\end{equation*}
\endgroup

Set $x(0)=\col(5,-8,10)$ and initialize all filter states to zero. During the learning phase, apply the input $u(t)=\bar K_0z(t)+\nu(t)$, where $\bar K_0\in\R^{m\times d_r}=\R^{2\times9}$ is an arbitrary gain, which is selected as $\bar K_0=0_{2\times9}$ in this example. Following \cite{Jiang2012}, the exploration signal $\nu$ is constructed by superposing sinusoidal signals with different frequencies to satisfy the persistence of excitation condition. 
The interval $[0,T_{\mathrm w}]$, with $T_{\mathrm w}=3$~s, is reserved for the state parametrization transient. Data are then collected over $[T_{\mathrm w},T_{\mathrm d}]$, where $T_{\mathrm d}=5$~s. Using integration windows of length $\Delta t=0.02$~s, the rank condition \eqref{eq:rankVI} can be satisfied. The collected data are reused at every VI iteration. 

\begin{figure}[!htbp]
\centering
\includegraphics[width=0.85\textwidth]{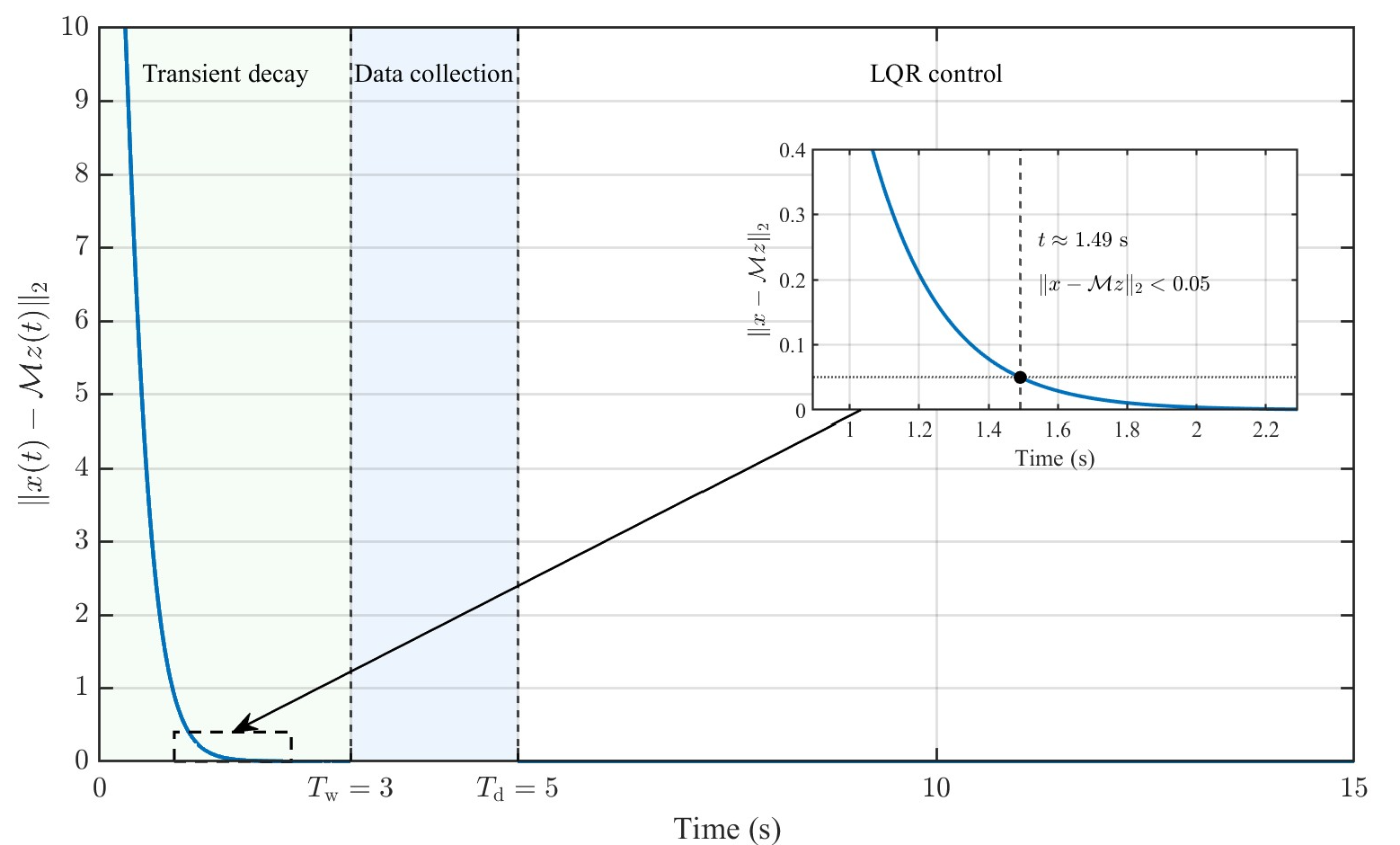}
\caption{State parametrization error during the transient, data-collection, and learned-control stages.}
\label{fig:paramcomparison}
\end{figure}

The simulation is divided into three stages: the decay of the state parametrization error over $[0,T_{\mathrm w}]$, data collection over $[T_{\mathrm w},T_{\mathrm d}]$, and LQR control from $t_0=T_{\mathrm d}$. Fig.~\ref{fig:paramcomparison} shows that the state parametrization error decreases rapidly during the first stage. $\|x-\mathcal Mz\|_2$ falls below $0.05$ at approximately $t=1.49$~s and continues to approach zero. Thus, the state parametrization error is negligible before data collection begins at $T_{\mathrm w}=3$~s.

\begin{figure}[!htbp]
\centering
\includegraphics[width=0.85\textwidth]{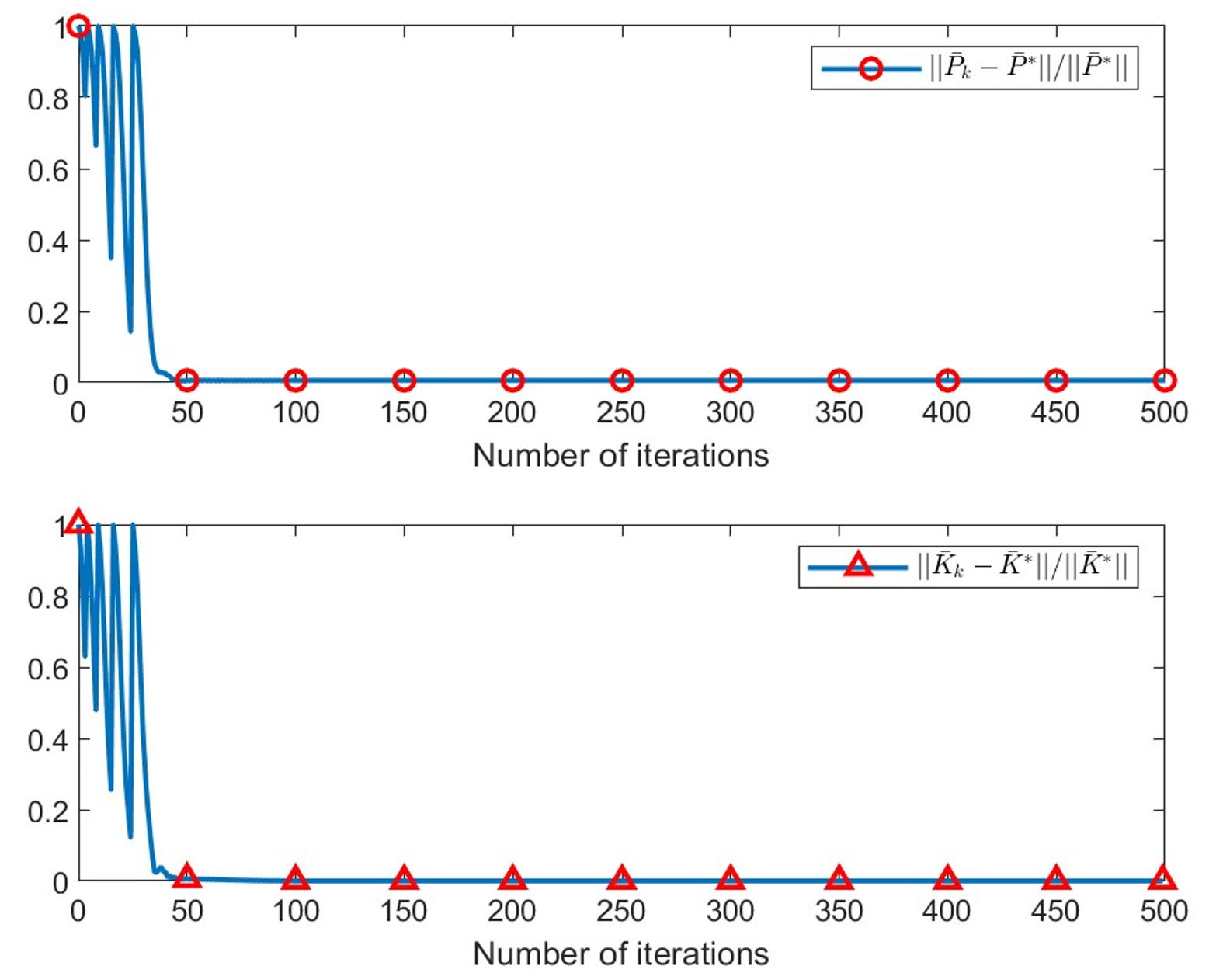}
\caption{Normalized errors of $\bar P_k$ and $\bar K_k$ relative to $\bar P^*$ and $\bar K^*$.}
\label{fig:gainconvergence}
\end{figure}

The iterations are performed with the step size $\alpha_k=1/(k^{0.6}+5)$ and the set
\begin{equation*}
\bar{\mathfrak B}_q=
\left\{H\in\mathbb S_+^{9}:\|H\|_F<1000(q+1)\right\}.
\end{equation*}
Choose $\bar P_0=0.01I_{d_r}$, and terminate the recursion when $\epsilon<10^{-2}$. Fig.~\ref{fig:gainconvergence} compares $\bar P_k$ and $\bar K_k$ with the optimal values $\bar P^*$ and $\bar K^*$, respectively. The two vertical axes show the dimensionless normalized errors $\|\bar P_k-\bar P^*\|_F/\|\bar P^*\|_F$ and $\|\bar K_k-\bar K^*\|_F/\|\bar K^*\|_F$.

\begin{samepage}
At the final iteration, partition the learned gain as
\begin{equation*}
\bar K_k=\begin{bmatrix}\bar K_k^1&\bar K_k^2\end{bmatrix},
\end{equation*}
where
\begingroup
\setlength{\arraycolsep}{4pt}
\begin{equation*}
\bar K_k^1=
\begin{bmatrix}
17.9568&-17.0550&-2.9709&-12.5567&15.0263\\
1.0841&0.2561&-0.6502&-0.7434&-0.2508
\end{bmatrix}.
\end{equation*}
\begin{equation*}
\bar K_k^2=
\begin{bmatrix}
-1.7795&57.4406&-44.1160&-17.2543\\
-0.3848&3.4546&0.6811&-3.7871
\end{bmatrix}.
\end{equation*}
\endgroup
\end{samepage}
\begin{samepage}
For comparison, partition the optimal output feedback gain as
\begin{equation*}
\bar K^*=\begin{bmatrix}\bar K^{*,1}&\bar K^{*,2}\end{bmatrix},
\end{equation*}
where
\begingroup
\setlength{\arraycolsep}{4pt}
\begin{equation*}
\bar K^{*,1}=
\begin{bmatrix}
17.9539&-17.0484&-2.9752&-12.5677&15.0427\\
1.0835&0.2598&-0.6535&-0.7585&-0.2292
\end{bmatrix}.
\end{equation*}
\begin{equation*}
\bar K^{*,2}=
\begin{bmatrix}
-1.7851&57.4525&-44.1253&-17.2560\\
-0.3921&3.4674&0.6724&-3.7900
\end{bmatrix}.
\end{equation*}
\endgroup
\end{samepage}
The corresponding normalized gain error is $\frac{\|\bar K_k-\bar K^*\|_F}{\|\bar K^*\|_F}
=5.15\times10^{-4}$, which shows that the learned gain is close to the optimal gain.

\begin{figure}[!htbp]
\centering
\includegraphics[width=0.85\textwidth]{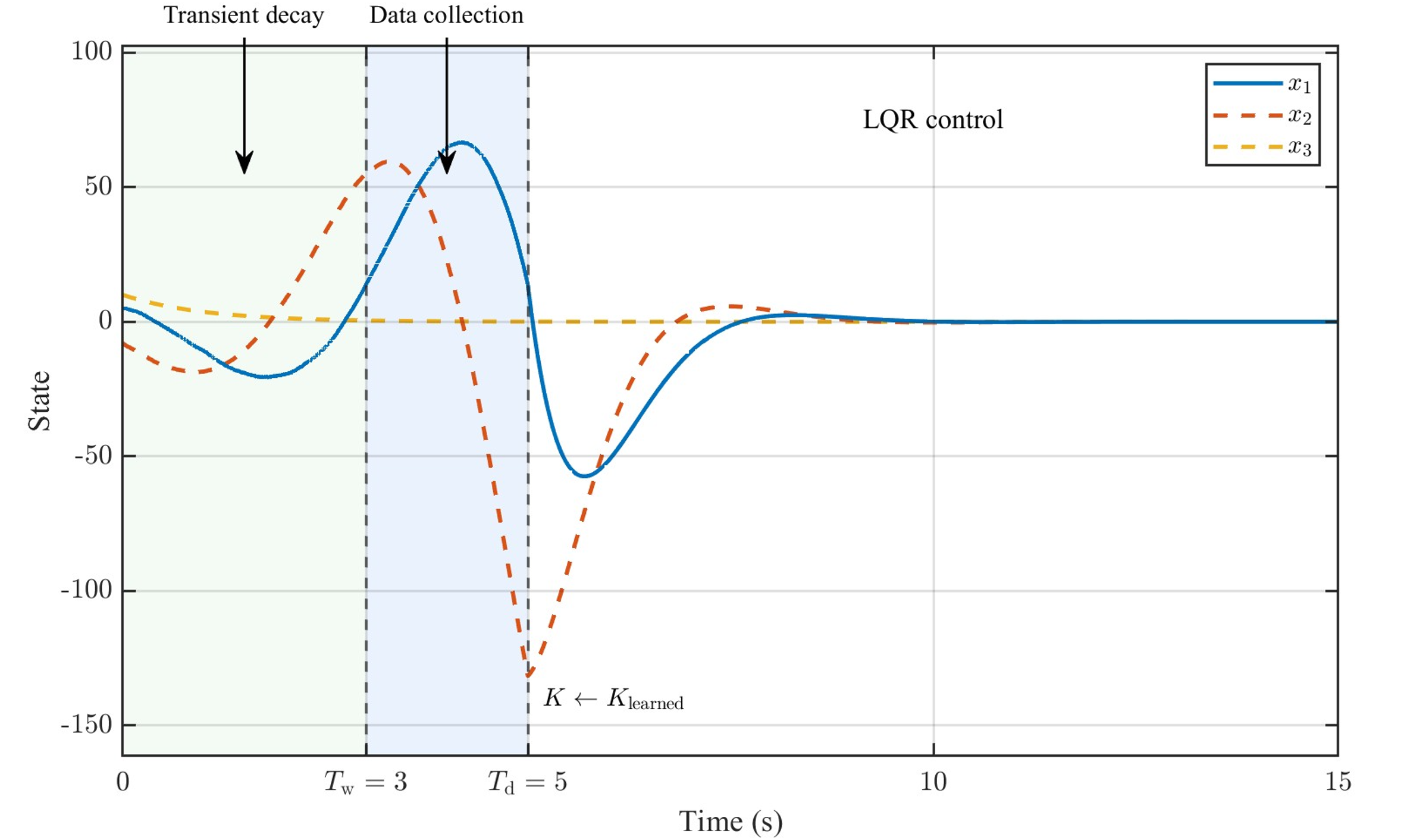}
\caption{State trajectories during the state parametrization transient, data collection, and learned LQR control.}
\label{fig:stateconvergence}
\end{figure}

After Algorithm~\ref{alg:VI} is run offline using the data collected over $[T_{\mathrm w},T_{\mathrm d}]$, the learned controller is applied at $t_0=T_{\mathrm d}=5$~s, an instance of $t_0\geq T_{\mathrm d}$. Fig.~\ref{fig:stateconvergence} shows the state trajectories during the three stages. Once the learned gain is applied, all three states converge to zero. In particular, the unstable controllable modes are stabilized, while the uncontrollable mode remains stable, demonstrating the applicability of the method to a stabilizable but uncontrollable MIMO system.

For this example, the conventional and proposed {filtered state} dimensions are $d_o=12$ and $d_r=9$, respectively. The complete formulation has $102$ nominal regression unknowns, whereas both the CPQR-reduced formulation in \cite{Chen2026} and the proposed formulation have $63$ unknowns. The proposed method achieves this dimension directly and requires neither data from the twelve-dimensional complete {filtered state} nor data-dependent component selection.

\FloatBarrier

\section{Conclusion}
\label{sec:conclusion}
This paper developed a new state parametrization approach for data-driven output feedback LQR of continuous-time MIMO systems. The Sylvester-equation construction directly generates an $n(m+1)$-dimensional filtered representation with a state parametrization matrix of full row rank. This direct construction reduces the computational burden and relaxes the solvability conditions of the conventional full-vector VI formulation, while avoiding CPQR decomposition and component selection on a larger filtered data set. The approach also applies to stabilizable and observable plants. By treating the {dynamics of the filtered representation} as an auxiliary LQR system, the analysis establishes Riccati solution equivalence and VI convergence under the ideal state parametrization. {The performance analysis accounts for the state parametrization transient and proves exponential decay of the gap between the implemented cost and the optimal cost of the original LQR problem initialized at the same plant state at the controller implementation time.} Future work will quantify the combined effects of finite-data state parametrization residuals, learning termination, and measurement noise, and pursue experimental validation.

\bibliographystyle{IEEEtran}
\bibliography{references}

\end{document}